\pdfoutput=1
\documentclass[preprint,11pt,fleqn]{elsarticle}

\usepackage{times}
\usepackage{amssymb}
\usepackage{amsmath}

\usepackage{bm}
\usepackage{bbm}
\usepackage{upgreek}
\usepackage{mathabx}
\usepackage[inline]{enumitem}
\usepackage{CJKutf8}
\usepackage{textgreek}
\usepackage{textcomp}

\usepackage[mathscr]{eucal}
\usepackage{eufrak}
\usepackage{pifont}

\usepackage[T1]{fontenc}

\usepackage[section]{algorithm}
\usepackage{algorithmicx}
\usepackage{soul}

\usepackage{endnotes}

\usepackage{subcaption}

\usepackage{graphicx}
\usepackage{comment}
\usepackage{url}

\usepackage{wrapfig}
\usepackage{tabularx}
\usepackage{booktabs}

\usepackage{makecell}

\usepackage{blkarray}

\usepackage{afterpage}

\usepackage[usenames,dvipsnames]{xcolor}

\definecolor{boxgrey}{gray}{0.88}

\journal{Blockchain: Research and Applications}

\allowdisplaybreaks

\begin{document}

\begin{frontmatter}

\title{A Blockchain-Based Confidentiality-Preserving Electronic Voting System, with Negligible-Knowledge Verification}

\author[man]{Brian Yim Tam\fnref{equal}}
\ead{byt411@hotmail.com}

\author[man,ast]{Talgar Bayan\fnref{equal}}
\ead{talgar.bayan@nu.edu.kz}

\author[man]{Richard Banach\fnref{equal}}
\ead{richard.banach@manchester.ac.uk}

\address[man]{Department of Computer Science, University of Manchester,\\
Oxford Road, Manchester, M13 9PL, U.K.}
\address[ast]{School of Computing and Artificial Intelligence (SCAI), Nazarbayev University,\\
53 Kabanbay Batyr Ave, Astana, 010000, Kazakhstan}

\fntext[equal]{These authors contributed equally to this work.}

\begin{abstract}
Electronic voting systems face critical security challenges, including ballot privacy, coercion resistance, and trust centralisation. Existing blockchain-based voting approaches typically sacrifice privacy for transparency or suffer from scalability limitations that prevent practical deployment. This paper presents a blockchain-based electronic voting system that combines homomorphic encryption with a negligible-knowledge verification technique to address these limitations. The system uses the Paillier cryptosystem for privacy-preserving vote tallying and smart contracts to eliminate centralised authorities. Voters authenticate using electronic ID credentials and can submit multiple votes to prevent coercion, with only the final vote counted. Universal verification of election results without revealing individual ballot contents is achieved using a negligible-knowledge verification technique. We implemented a working prototype on the Ethereum blockchain and evaluated its performance. Vote encryption requires 35 milliseconds per ballot, while homomorphic tallying scales linearly with vote count, processing 100,000 votes in under one second. The system satisfies core e-voting requirements: voter authentication, ballot privacy, individual and universal verifiability, and trustless operation. The approach represents a significant improvement over existing blockchain voting systems by maintaining both privacy and verifiability while providing practical performance for large-scale elections.
\end{abstract}

\begin{keyword}
blockchain \sep electronic voting \sep homomorphic encryption \sep Paillier cryptosystem \sep negligible-knowledge verification \sep Ethereum
\end{keyword}

\end{frontmatter}

\section{Introduction}
\label{sec-intro}

Electronic voting systems represent a fundamental challenge in democratic governance, requiring the simultaneous achievement of transparency, privacy, and trust distribution. While paper-based voting remains predominant in national elections worldwide \cite{paperCommon} due to its auditability and resistance to large-scale manipulation, the limitations of traditional approaches have motivated extensive research into cryptographically secure electronic alternatives. These security concerns, compounded by fears of foreign interference in democratic processes, have led several jurisdictions to revert to paper-verifiable systems \cite{paperUSA}, illustrating the persistent challenges in electronic voting deployment.

Internet voting introduces additional complexity beyond in-person electronic systems, as votes must traverse potentially hostile networks and be processed on devices that may be compromised by malware. The cryptographic voting literature has established theoretical foundations for secure electronic elections through mix networks \cite{chaum1981untraceable}, homomorphic encryption schemes \cite{paillier}, and receipt-free protocols \cite{benaloh1994receipt,sako1995receipt}. Advanced systems have demonstrated coercion resistance through protocols like JCJ \cite{juels2005coercion}, implemented in systems such as Civitas \cite{clarkson2008civitas}. However, practical deployments remain constrained by the complexity of balancing privacy, verifiability, and usability requirements. Estonia represents the most significant example of national-scale internet voting deployment \cite{estoniaEVote}, though comprehensive security analyses have revealed substantial trust assumptions and implementation vulnerabilities \cite{springall2014security}. Despite demonstrated interest in internet voting across multiple jurisdictions \cite{eVoteSurvey,eVoteSurveyUK,eVoteSurveyURL} and successful pilot deployments \cite{eVoteTrialUK1,eVoteTrialUK2}, large-scale implementation remains limited due to fundamental security and trust concerns \cite{eVoteNoUK1,eVoteNoUK2}.
Our approach enables encrypted vote tallying without revealing individual ballot choices while maintaining universal verifiability through cryptographic proofs that eliminate reliance on trusted tallying authorities. The system employs Ethereum's proof-of-stake infrastructure \cite{grandjeanEthereumParticipation2024} as an immutable public bulletin board while using secret sharing \cite{shamirSecret} to distribute decryption keys among multiple independent parties. Specifically, this work addresses three critical challenges in blockchain-based voting: (1) achieving ballot privacy in transparent distributed ledger systems through homomorphic encryption, (2) enabling universal result verification without trusted authorities via a non-interactive negligible-knowledge verification technique, and (3) providing coercion resistance through cryptographic protocols rather than relying solely on physical security measures such as vote replacement mechanisms.

The primary contributions of this research are: (1) a concrete integration of Paillier homomorphic encryption with Ethereum blockchain infrastructure that preserves ballot secrecy while enabling public verification, (2) a complete prototype implementation demonstrating practical feasibility for elections with up to $10^8$ participants through optimized ballot encoding and gas-efficient smart contract design, and (3) a comprehensive performance analysis revealing both the capabilities and fundamental limitations of current blockchain-based voting approaches, including detailed cost and scalability assessments, (4) public verification of results via a negligible-knowledge verification technique.

While our approach addresses several key challenges in blockchain-based electronic voting, significant limitations persist. Current blockchain infrastructure imposes throughput constraints that limit practical deployment scale, with Ethereum's current capacity supporting only on the order of 10,000 votes per hour, even if every block were filled with nothing but ballots. The system requires secure key management ceremonies for distributed decryption, introducing procedural complexity that may challenge practical deployment. Client-side security remains a fundamental concern, as vote manipulation on compromised devices represents a scalable attack vector that cryptographic protocols alone cannot address.

The remainder of this paper is structured as follows. Section~\ref{sec-iss} examines fundamental challenges in electronic voting system design and the specific properties that blockchain technology might address. Section~\ref{sec-rel} surveys relevant work in cryptographic voting protocols and existing blockchain applications to elections, identifying gaps that motivate our approach. Section~\ref{sec-req} establishes comprehensive security and functional requirements that guide our system design. Section~\ref{sec-tech} reviews the cryptographic primitives and blockchain technologies underlying our implementation. Section~\ref{sec-des} presents the complete system architecture and protocols, including detailed descriptions of setup, registration, voting, tallying, and verification phases. Section~\ref{sec-impl} describes our Ethereum-based prototype implementation and optimisation strategies. Section~\ref{sec-req-ful} analyses how the implemented system addresses the established requirements. Section~\ref{sec-eval} provides comprehensive performance evaluation and identifies fundamental limitations that constrain practical deployment. Section~\ref{sec-sec-anal} undertakes a more formal security analysis of the proposed approach, including a negligible-knowledge verification technique. Section~\ref{sec-conc} concludes with implications for future work in blockchain-based democratic systems.

\section{Issues in E-Voting}
\label{sec-iss}

\subsection{Fundamental Issues}

Electronic voting systems must address core security challenges that traditional paper systems resolve through physical procedures and human oversight.
{\bf Individual Verifiability:} In traditional paper-ballot systems, individual verifiability is achieved as voters physically deposit their ballots into ballot boxes under public observation. In e-voting, this requires providing voters with receipts of their votes, enabling them to confirm their votes were cast and recorded as intended. However, such receipts can enable voter coercion by providing means for voters to prove how they voted to malicious parties \cite{benaloh1994receipt}. {\bf Universal Verifiability:}
In regular elections, universal verifiability is achieved through public vote tallying observed by poll watchers and members of the public. Electronic voting systems must simulate this transparency, particularly ensuring votes cannot be opened until the election concludes. Additionally, the tallying process must be observable by the public to ensure result correctness. Most schemes struggle to achieve this while maintaining ballot secrecy. {\bf Central Authority:}
The electoral authority holds elections and tallies final results, requiring voters to trust it acts in good faith. A malicious electoral authority could easily alter election outcomes by stealing voter credentials or manipulating the tallying process. This is easier to achieve digitally than physically, as procedures are performed invisibly by code rather than openly and visibly by people. E-voting systems that rely on central servers become single points of failure and vulnerability.

\subsection{Using a Blockchain}

Blockchain technology provides two distinct advantages for e-voting systems: 
\begin{enumerate*}[label=\arabic*.]
  \item A private/public keypair replaces voter credentials. Although this does not solve voter authentication issues, the voting system can confirm vote validity by checking the public key casting the vote, without possibility of vote manipulation through credential theft. 
  \item No need to rely on a central server for vote processing or public bulletin board operation, as the blockchain itself serves as the public bulletin board. Vote-counting correctness can be verified using zero-knowledge proofs, as all cast votes are publicly visible and subject to no censorship.
\end{enumerate*}

However, blockchain-based voting faces significant challenges. Most blockchain systems provide pseudonymous rather than anonymous transactions, potentially compromising voter privacy. The public nature of blockchain data conflicts with ballot secrecy requirements. Additionally, current blockchain networks impose throughput constraints incompatible with large-scale elections, with Ethereum processing approximately 15 transactions per second \cite{ethScaling}.

\section{Related Work}
\label{sec-rel}

Electronic voting research has evolved through several distinct phases, beginning
with foundational cryptographic work in the 1980s and progressing through
practical system deployments to contemporary blockchain-based approaches. This
evolution reflects both advances in cryptographic techniques and growing
understanding of the complex requirements for secure, verifiable, and trustworthy
electronic elections. Recent comprehensive surveys confirm that the field
continues to develop rapidly, with blockchain-integrated systems attracting
particular attention as a means of addressing trust centralisation and
transparency shortcomings~\cite{vladucu2023evoting,
hajian2024blockchain, ohize2025blockchain}.

The theoretical foundations of secure electronic voting emerged from early work on
anonymous communication and secure multi-party computation. Chaum's pioneering
research on mix networks~\cite{chaum1981untraceable} established the fundamental
principles for anonymous message transmission that would later become central to
many voting system designs. This work demonstrated how cryptographic techniques
could provide strong privacy guarantees even in the presence of adversarial network
observers, laying the groundwork for subsequent developments in electronic voting.
The first cryptographically secure election scheme was proposed by Cohen and
Fischer~\cite{cohen1985robust}, who introduced the concept of homomorphic tallying
using threshold cryptography. Their work established the possibility of conducting
verifiable elections without requiring complete trust in any single authority,
though their initial scheme did not provide ballot privacy during the tallying
process. This limitation motivated subsequent research aimed at addressing the
competing requirements of transparency and privacy in electronic elections.
The formalisation of receipt-freeness by Benaloh and
Tuinstra~\cite{benaloh1994receipt} marked a crucial advance in understanding voter
coercion. Their work established that preventing voters from proving their choices
is essential for maintaining election integrity, as the ability to provide such
proof enables both vote buying and voter intimidation. However, their analysis
revealed the fundamental tension between individual verifiability and coercion
resistance that continues to challenge system designers. Sako and Kilian extended
this understanding through their receipt-free mix-type voting
scheme~\cite{sako1995receipt}, which demonstrated how mix networks could be adapted
specifically for voting applications. Their approach combined the anonymity
properties of mix networks with homomorphic encryption to provide both privacy and
verifiability, establishing a template that influenced many subsequent designs.

The development of multi-authority election schemes represented a significant
advance in addressing trust distribution concerns. Cramer, Franklin, Schoenmakers,
and Yung~\cite{cramer1996multi} proposed the first practical scheme that could
handle multiple candidates while distributing trust among several authorities.
Their work demonstrated that the computational overhead of cryptographic voting
could be made linear in the number of votes, making large-scale elections feasible.
This was further refined by Cramer, Gennaro, and
Schoenmakers~\cite{cramer1997secure}, whose optimised multi-authority scheme
achieved both security and efficiency properties that made it suitable for practical
deployment.

Hirt and Sako~\cite{hirt2000efficient} made important contributions to
receipt-free voting by identifying flaws in earlier schemes and proposing the first
practical receipt-free system based on homomorphic encryption. Their work
established that meaningful receipt-freeness could be achieved through careful
protocol design, though it required certain physical assumptions about
communication channels between voters and authorities. Their analysis revealed that
previous claims of receipt-freeness in multi-authority schemes were incorrect,
highlighting the subtlety of achieving this property in practice.

\subsection{Practical Systems and Deployment Experiences}

The practical implementation of theoretical advances was demonstrated through
several influential systems that bridged the gap between cryptographic research and
real-world deployment. Baudron et al.~\cite{baudron2001practical} developed one of
the first multi-candidate election systems based on the Paillier cryptosystem,
providing both public verifiability and robustness against coalitions of malicious
authorities. Their work showed that the theoretical advances in homomorphic
encryption could be translated into practical voting systems suitable for real
elections. Helios, developed by Adida~\cite{adida2008helios}, represented a
breakthrough in making cryptographic voting accessible through web-based interfaces.
The system employed ElGamal encryption and provided universal verifiability while
maintaining ballot secrecy, demonstrating that sophisticated cryptographic
techniques could be effectively integrated into user-friendly interfaces. Helios
has been deployed in hundreds of real elections, from university governance to
professional associations, providing valuable insights into the practical challenges
of cryptographic voting. The Pr\^{e}t \`{a} Voter system~\cite{ryan2009pret}
introduced an innovative approach that maintained the familiar experience of paper
voting while providing end-to-end cryptographic verification. By using pre-printed
ballots with encrypted candidate orderings, the system enabled voters to use
traditional paper-based procedures while achieving strong security properties.
This design philosophy addressed one of the persistent challenges in electronic
voting: maintaining voter confidence through familiar processes while providing
cryptographic security guarantees.

Scantegrity~\cite{chaum2008scantegrity} demonstrated how existing optical scan
infrastructure could be enhanced with cryptographic verification capabilities. The
system allowed voters to obtain confirmation codes that enabled them to verify their
ballots were correctly included in the tally without revealing their choices. This
approach showed how incremental improvements to existing voting infrastructure
could provide significant security benefits without requiring complete system
replacement. The quest for stronger security properties led to the development of
coercion-resistant systems. Juels, Catalano, and
Jakobsson~\cite{juels2005coercion} introduced a more powerful adversary model that
accounts for physical coercion and vote buying, proposing the JCJ protocol that
allows voters to submit fake credentials when coerced. This work fundamentally
changed how researchers approach the problem of voter coercion, establishing
security models that account for threats beyond purely cryptographic attacks.
Civitas~\cite{clarkson2008civitas} demonstrated that the JCJ approach could be
implemented as a practical system suitable for remote voting, providing formal
security guarantees through both cryptographic proofs and information-flow analysis.

Real-world deployment experiences have provided sobering lessons about the gap
between theoretical security and practical implementation. The comprehensive
security analysis of Estonia's i-Voting system by Springall et
al.~\cite{springall2014security} revealed significant vulnerabilities in what was
considered one of the most advanced deployments of internet voting. Their findings
highlighted issues ranging from client-side security vulnerabilities to inadequate
cryptographic implementations, demonstrating the difficulty of achieving robust
security in deployed systems.

Among more recent prototype systems, Kothari et al.~\cite{kothari2025trustchain}
introduced TrustChain, a smart-contract-based voting platform deployed on the
Telos blockchain that streamlines voter registration, ballot submission, and
result tallying using Solidity smart contracts and basic cryptographic hashing.
While TrustChain demonstrates the feasibility of a complete end-to-end
implementation, it does not incorporate homomorphic tallying or zero-knowledge
proofs, leaving vote secrecy during the counting phase unaddressed.
Baniata and Caluna~\cite{baniata2025bpvot} proposed BP-Vot, a system that deploys
a novel $(k,\epsilon)$-differential privacy mechanism atop Hyperledger Besu smart
contracts and uses Self-Sovereign Identities for voter authentication. Their
evaluation over a cloud-based permissioned network demonstrated roughly 24\%
latency improvement over prior art, though the statistical noise inherent in
differential privacy means that individual vote counts are approximated rather than
exact, a trade-off with significant implications for close elections.

\subsection{Advanced Cryptographic Techniques and Verification}

\begin{table}
\caption{Existing Work on E-Voting}
\begin{center}
\begin{tabular}{|p{0.2\textwidth}|p{0.2\textwidth}|p{0.1\textwidth}|p{0.1\textwidth}|p{0.1\textwidth}|p{0.1\textwidth}|p{0.1\textwidth}|}
\specialrule{2pt}{0pt}{0pt}
Voting System & Model & Centralised Credentials & Coercion Prevention & Individual Verifiability & Universal Verifiability & Public Blockchain \\
\specialrule{1.2pt}{0pt}{0pt}
Lee et al. \cite{leeVoting} & Address-per-candidate & Yes - TTP & Multiple Votes & Yes & Yes & Possible \\ \hline
McCorry et al. \cite{openVoteNetwork} & Cyclic Zk-Proof & No & None & Full & Yes & Yes \\ \hline
Bistarelli et al. \cite{bistarelliVoting} & Address-per-candidate & Yes - TTP & None & Full & Yes & Possible \\ \hline
Liu and Wang \cite{liuWang} & Blind Signatures & Yes & None & Full & Yes & Possible \\ \hline
Tarasov and Tewari \cite{tarasovVoting} & Zcash Transactions & Yes & Yes & Full & Yes & Yes \\ \hline
BroncoVote \cite{broncoVote} & Smart Contract \newline Homomorphic Encryption & Yes & None & No & No & Yes \\ \hline
Khan et al. \cite{khanVoting} & Address-per-candidate \newline Database & Yes & None & No & No & No \\ \hline
Agora \cite{agora} & Commercial & - & Multiple Votes & Yes & Yes & Yes \\ \hline
Hardwick et al. \cite{hardwickVoting} & Commit-and-reveal & Yes & Multiple Votes & Full & Yes & Possible \\ \hline
Koç et al. \cite{kocVoting} & Smart Contract & - & None & Full & Yes & Yes \\ \hline
Voatz \cite{voatz} & Commercial & Yes & None & No  & Yes & No \\ \hline
Pawlak et al. \cite{pawlakVoting} & Blockchain-connected EVMs & No & Yes & Full & Yes & No \\ \hline
Verify-Your-Vote \cite{verifyyourvote} & Pre-generated Ballots & Yes & None & Full & Yes & Possible \\ \hline
Khoury et al. \cite{khouryVoting} & Smart Contract & Yes & None & Full & Yes & Yes \\ \hline
Christodoulou and Christodoulou \cite{christodoulou} & Smart Contract & No & None & Full & Yes & Yes \\ \hline
Kugusheva and Yanovich \cite{kugusheva2019ring} & Ring Signatures & No & None & Full & Yes & Yes \\ \hline
TrustChain \cite{kothari2025trustchain} & Smart Contract \newline Hash-based & Yes & None & Full & Yes & Yes \\ \hline
BP-Vot \cite{baniata2025bpvot} & Smart Contract \newline Differential Privacy & SSI-based & None & Partial & Partial & No \\ \hline
Emami et al. \cite{emami2023scalable} & ZKP (off-chain) & No & Weak & Full & Yes & Yes \\ \hline
\textbf{Proposed} & \textbf{Homomorphic Encryption \newline Negligible-Knowledge Proof} & \textbf{No (e-ID)} & \textbf{Multiple Votes} & \textbf{Full} & \textbf{Yes} & \textbf{Yes} \\
\specialrule{2pt}{0pt}{0pt}
\end{tabular}
\label{tab-existing}
\end{center}
\end{table}

The robustness of cryptographic voting systems became a focus of research as
deployment experience revealed vulnerabilities in the supporting infrastructure.
Jakobsson, Juels, and Rivest~\cite{jakobsson2002making} addressed the problem of
mix network robustness through randomised partial checking, providing techniques to
detect and recover from failures in the anonymisation process. Neff~\cite{neff2001verifiable}
contributed verifiable shuffle techniques that enabled public verification of mix
network operations, addressing concerns about the integrity of the anonymisation
process. Self-tallying election schemes, as developed by Kiayias and
Yung~\cite{kiayias2002self}, represent attempts to eliminate trusted authorities.
These approaches enable voters to participate in distributed tallying processes
without requiring trust in any central entity, though they typically require more
sophisticated protocols and greater participation from voters.

The evolution of secret sharing and verifiable computation has provided new tools
for voting system design. Schoenmakers~\cite{schoenmakers1999publicly} developed
publicly verifiable secret sharing schemes that enable transparent verification of
threshold operations, providing techniques that are particularly valuable for
distributed key management in voting systems. These advances in cryptographic
primitives have enabled more sophisticated approaches to trust distribution and
verification in electronic voting systems.

\subsection{Blockchain-Based Approaches and Contemporary Challenges}

The emergence of blockchain technology has prompted extensive research into its
application to electronic voting, though most early proposals suffered from
fundamental design flaws. The distributed nature of blockchain systems appears to
address concerns about centralised points of failure, while the immutability of
blockchain records provides strong integrity guarantees. However, the application of
blockchain technology to voting presents unique challenges, particularly regarding
ballot privacy and scalability. Recent surveys by Hajian Berenjestanaki et
al.~\cite{hajian2024blockchain}, Vladucu et al.~\cite{vladucu2023evoting}, and
Ohize et al.~\cite{ohize2025blockchain} collectively reviewed over 250 published
proposals, confirming that while security, transparency, and decentralisation are
consistently emphasised as primary benefits, scalability and usability remain
insufficiently addressed across the field.

Most blockchain-based voting proposals sacrifice essential privacy properties for
transparency. Simple approaches that record votes as blockchain transactions
inevitably compromise voter privacy, as blockchain data is typically public and
immutable. More sophisticated approaches attempt to address privacy concerns through
various cryptographic techniques, but often introduce new vulnerabilities or
practical limitations that make them unsuitable for high-stakes elections. The ring
signature approach of Kugusheva and Yanovich~\cite{kugusheva2019ring} is
representative of one such direction: by exploiting linkable ring signatures on
Ethereum, the system provides voter anonymity within a group without relying on a
trusted authority, but it does not provide coercion resistance and incurs
significant gas costs as the ring size grows. Similarly, the comparative analysis of
Sharp et al.~\cite{sharp2024blockchain} surveys cryptographic techniques from token
models through ZKP-based designs and proposes integrating the Borda count and
Condorcet method into an amended blockchain structure, yet coercion resistance
remains absent from the design. Emami et al.~\cite{emami2023scalable} take a
different approach by moving the computationally intensive zero-knowledge proof
generation off-chain while maintaining only a constant-size on-chain footprint,
achieving a form of scalability that directly addresses Ethereum's throughput
constraints; however, their reliance on a tallying authority reintroduces a degree
of trust centralisation.

The scalability constraints of current blockchain systems pose significant
challenges for large-scale elections. The throughput limitations of major blockchain
networks mean that national elections would likely result in prohibitive transaction
costs or unacceptable delays, potentially disenfranchising voters who cannot afford
higher fees or cannot wait for transaction confirmation.

Table~\ref{tab-existing} summarises the characteristics of the systems surveyed,
including both the works discussed above and the system proposed in this paper. The
table reveals several persistent patterns. The majority of systems achieve basic
integrity and verifiability properties, yet coercion resistance through
cryptographic means rather than operational procedures remains rare. Privacy is
typically handled by either homomorphic encryption or zero-knowledge proofs, but
rarely both together. Ethereum dominates platforms; permissioned chains such
as Hyperledger appear in systems that prioritise throughput over decentralisation.
Full working implementations, when present, are mostly small-scale prototypes.
Notably, no existing blockchain-based proposal combines homomorphic tallying with a
non-interactive proof of decryption correctness on a public chain while also
providing coercion resistance through vote replacement — the combination that
characterises the approach developed in this paper.

The persistent challenges in electronic voting system design reflect fundamental
tensions between competing requirements. The need for transparency conflicts with
privacy requirements, while usability considerations often compromise security
properties. More secure systems typically require greater technical sophistication
from voters, potentially creating barriers to democratic participation. Trust
distribution remains a central challenge across all technological approaches, with
traditional cryptographic systems requiring trust in designated authorities while
blockchain systems shift trust to the broader network of participants.

The privacy challenges inherent in permissionless blockchain architectures are
not unique to voting applications. A broader examination of these challenges,
covering transaction linkability, pseudonymity limitations, and the tension
between transparency and confidentiality in public ledgers, is provided
in~\cite{bayan2023exploring} and developed further in~\cite{bayan2025permissionless},
which surveys recent trends, known attack vectors, and candidate solutions
including zero-knowledge proofs, ring signatures, and stealth addresses across
the permissionless blockchain landscape. The system design choices made in the
present work --- in particular the reliance on homomorphic encryption rather than
mixnets, and the use of a non-interactive verification technique for decryption
correctness --- are consistent with the secure development principles and
architectural recommendations established in that line of
work~\cite{bayan2025privacy}.

The work presented in this paper addresses several of these identified gaps by
combining Paillier homomorphic encryption with blockchain technology to achieve both
privacy protection and decentralised trust. Our approach uses a non-interactive
negligible-knowledge verification technique to enable universal verifiability while maintaining ballot
secrecy, representing an advancement over existing blockchain-based approaches that
typically sacrifice privacy for transparency. The integration of these techniques
provides a foundation for addressing the scalability and privacy challenges that
have limited the practical deployment of previous blockchain voting systems while
maintaining the security properties established by decades of cryptographic voting
research.

\section{Requirements for Electronic Voting}
\label{sec-req}

Electronic voting would seem to be a good candidate for standardisation, and
the first international standards on e-voting were issued in 2004 by the Council of Europe (CoE), an intergovernmental organisation unaffiliated with the European Union \cite{eVoteStandardsOld}. These guidelines form the basis for the success criteria of a secure and functional electronic system. However, these standards also assume that the electoral authority is always acting in the best interest of the general public and is not compromised, which cannot always be assumed to be the case. Therefore, to guarantee the integrity of elections held using the voting system proposed here, the following criteria are defined using the CoE guidelines, and these form the basis of our work: 

\begin{enumerate}

\item \textbf{Voter Authentication:} Only eligible voters should be allowed to cast a ballot.

\item \textbf{Voter Privacy:} Ballots that have been cast should be untraceable to the identity of the voter to prevent \textit{voter coercion}, where a voter is intimidated or threatened, to compel voting for a particular party or candidate.

\item \textbf{Vote Secrecy:} The voting option chosen by the voter should not be visible once a ballot has been cast, up until results are tallied. Given that public votes could lead to voter coercion and may affect the outcome of the election, this principle should be maintained for the individual voter, the general public, and the election authority.

\item \textbf{Individual Verifiability:} The voter should be assured, to a very high degree of confidence, that their vote: a) contains their desired choice and was not tampered with. b) was cast and received correctly by the election authority. c) is taken into account and tallied during the tallying process.

\item \textbf{Universal Verifiability:} Once the election has concluded, any party should have the ability to verify that the published result is the summation of all valid votes.

\item \textbf{Trustlessness:} The system should be designed to reduce the number of centralised components. This includes avoiding the use of centralised servers to hold the election and minimising the involvement of the election authority as much as possible.

\end{enumerate}

\section{Technical Background}
\label{sec-tech}

In this section, we briefly overview the key technical ingredients that figure in our design.

\subsection{Asymmetric Cryptography}

Public/private key cryptography, or \textit{asymmetric cryptography}, forms the basis of modern cryptography, and relies on a mathematically related pair of keys. The \textit{public key} is a key that can be known to others, whereas its corresponding \textit{private key} must be kept secret. These can be used to encrypt messages and to sign messages. Asymmetric encryption enables much modern digital technology, in particular, blockchain.

\subsection{Blockchain}

A \textit{blockchain} is generally a write-only, immutable distributed ledger or database that stores data in batches known as \textit{blocks}. The data is organised sequentially like a linked list, with new data appended to the chain through a consensus protocol agreed to by participants of the network. Immutability is ensured through the use of a cryptographic hash in every block, in such a way that a valid hash of a new block depends on its contents, a timestamp, a nonce (having defined properties), and the hash of the preceding block. Blocks thus become immutable, as changing a block means recomputing all subsequent block hashes and discovering corresponding new nonces (a task that is deliberately designed to be hard); moreover, having the result accepted by a majority of the distributed network. 

Generally, blockchains can be categorised as \textit{public} (or \textit{permissionless}) and \textit{private} (or \textit{permissioned}). Public blockchains use an open consensus protocol, whereby anyone can participate and add information to the chain; this is the case for all cryptocurrencies. Private blockchains are typically used between organisations, particularly where the data involved is sensitive or confidential. As the number of participants is typically lower and they are assumed to be trustworthy, lower costs and higher data throughput can be achieved \cite{publicPrivate}.

\subsection{Homomorphic Encryption}

Homomorphic encryption allows operations to be performed on data that has been encrypted, without prior decryption. E.g., given plaintexts $D_1$ and $D_2$,
and their ciphertexts under encryption scheme Enc with key $k$ giving
$\text{Enc}_k(D_1)$ and $\text{Enc}_k(D_2)$, applying operation $Op_\text{P}$
to the plaintexts and encrypting, is equivalent to applying operation
$Op_\text{C}$ to the ciphertexts:
\begin{align*}
& \text{Enc}_k(Op_\text{P}(D_1,D_2)) =
  Op_\text{C}(\text{Enc}_k(D_1),\text{Enc}_k(D_2))
\end{align*}
Using this, encrypted confidential data can be processed, in public (e.g., in the cloud), without the need to decrypt it first \cite{homomorphicDefinition}. Encryption algorithms with homomorphic properties can be classified into the following \cite{homomorphicClassify}:
\begin{itemize}
\item \textbf{partially homomorphic}: one operation is possible on encrypted data, e.g., \textit{addition};
\item \textbf{somewhat homomorphic}: can perform more than one operation, but the number of operations is limited;
\item \textbf{fully homomorphic}: supports more than one operation, e.g., both \textit{addition} and \textit{multiplication} operations, and theoretically any other needed function, without restriction.
\end{itemize}
Key application areas for homomorphic encryption include medical data for analytics, social media data for advertising algorithms, and, most importantly, voting systems. However, the computational requirements for performing basic operations on a large number of inputs using fully homomorphic algorithms are typically extremely costly \cite{homomorphicCost}. This must be factored into the design of applications using homomorphic encryption.

\subsubsection{The Paillier Cryptosystem for Homomorphic Encryption}

Homomorphic encryption is crucial in preventing voter coercion by ensuring voter privacy and vote secrecy. The most common homomorphic algorithm used is ElGamal \cite{elgamal}, which is multiplicatively homomorphic. For tallying purposes, an additively homomorphic algorithm is needed. Although ElGamal can be adapted to be additively homomorphic, it is not suitable for large plaintexts as decryption requires the computation of a discrete logarithm \cite{elgamalAdd}. As a result, the ideal algorithm for this use case is the Paillier Cryptosystem \cite{paillier}.

The Paillier Cryptosystem is a randomised additively (partially) homomorphic system. A Paillier public/private keypair can be generated as follows:

\begin{enumerate}

\item Randomly select two large prime numbers $p$ and $q$ and calculate $N = pq$.

\item Calculate $\lambda$, the lowest common multiple of $p - 1$ and $q - 1$.

\item Randomly select an integer $g$ such that $g \in \mathbb{Z}_{N^2}^*$
(where $\mathbb{Z}_{K}^*$ is the multiplicative group of coprimes mod $K$).

\item Verify that $\mu$ exists, where $\mu = (L(g^{\lambda} \bmod N^2))^{-1} \bmod N$, and $L(x) = (x-1)/N$.

\end{enumerate}

\noindent The generated $(N, g)$ is the public key, while $\lambda$ (from which $\mu$ follows) is the private key. Encryption of a plaintext $M$, using the public key $(N, g)$ and random factor $r \in \mathbb{Z}_{N}^*$ can be carried out by:
\begin{align*}
& \text{Enc}_{(N, g)}(M,r) = C = g^M \cdot r^N \bmod N^2
\end{align*}
while decryption of a ciphertext $C$ can be carried out by:
\begin{align*}
& \text{Dec}_\lambda(C) = M = L(C^{\lambda}\bmod N^2) \cdot \mu \bmod N
\end{align*}
\subsection{Zero-knowledge Proofs}

A \textit{zero-knowledge proof} (or \textit{zk-proof}) is one that ``convey(s) no additional knowledge other than the correctness of the proposition in question'' \cite{zkProofDefinition}. In essence, a zk-proof can be used to prove the knowledge of a secret, or to prove the correct evaluation of an algorithm or function without revealing its inputs. This is particularly useful in homomorphic encryption. Given a plaintext $M$ which is encrypted using a randomised encryption scheme $\text{Enc}$ using key $k$ and random factor $r$ to obtain ciphertext $C$, a {\it prover} {\bf P} can prove that:
\begin{align*}
& C = \text{Enc}_k(M, r)
\end{align*}
without revealing the secret key $k$ or the random factor $r$, let alone the plaintext $M$. To do so, a {\it verifier} {\bf V} typically must issue a \textit{verifier challenge} to the prover, who will use this information to construct a zero-knowledge {\it response}. 

\textit{Non-interactive zero-knowledge proofs} were introduced by Blum et al. \cite{ nonInteractZKProof} as a means to eliminate interaction between the prover and verifier through the introduction of a \textit{common reference string}. Interactive zero-knowledge proofs of knowledge can also be made non-interactive through the use of the Fiat-Shamir heuristic \cite{fiatShamir}, which is suitable for applications where constant communication between a prover and verifier is impractical. A further improvement is made through the introduction of the \textit{zk-SNARK}, or \textit{zero-knowledge succinct non-interactive argument of knowledge}, a type of non-interactive zero-knowledge proof that is orders of magnitude easier to verify than to compute \cite{zkSNARK}. Despite this, the use of zk-SNARKs requires a trusted setup phase, which generates data that could be used to create fake proofs, making them unsuitable for many applications. A notable use of zk-SNARKs is Zcash, a cryptocurrency which supports completely anonymous and private transactions \cite{zcash}.

\section{System Design}
\label{sec-des}

In this section, we discuss how the technologies and techniques outlined in Section \ref{sec-tech} can be used to achieve the goals set out in Section \ref{sec-req}. 

\subsection{Design Choices}

The following decisions were made to meet the project requirements:

\textbf{Voter Authentication and Privacy:} To authenticate the voter’s eligibility while preserving their privacy, several assumptions must be made for the geographical region where this election system is employed:
\begin{enumerate}
\item A national electronic ID (e-ID) system is in use.
\item Each e-ID stores a set of public/private keys, randomly generated at the time of issuance.
\item The public/private keys are already used in several existing electronic services, such as government platforms or authentication for online banking.
\item Voters wishing to use the proposed electronic voting system have access to an e-ID reader.
\end{enumerate}
These assumptions are valid for the entirety of continental Europe \cite{eID} and are necessary to eliminate the role of a \textit{registrar} in the system. Such a role would inevitably be centralised and violate the principle of trustlessness.

\textbf{Vote Secrecy:} The use of voting tokens would easily enable voter coercion as votes would not be kept secret; therefore, votes are sent within the transaction data without the use of custom tokens. Although \texttt{private} variables exist in most smart contract languages, data stored in these variables is still accessible through inspection of the blockchain. Counterintuitively, the effect of the \texttt{private} modifier only applies within smart contracts. As a result, all votes must be encrypted before being appended to the blockchain; failure to do so would compromise election integrity by revealing provisional results.

\textbf{Individual Verifiability}: Transactions on a public blockchain are visible to anyone; hence, voters can confirm that their ballot is cast correctly.

\textbf{Universal Verifiability}: Homomorphic encryption will be used to tally votes. Given that all cast ballots are publicly available, any party can verify the correctness of the ciphertext of the final tally.

\textbf{Trustlessness:} To preserve voter privacy, homomorphic encryption is favoured over a mixnet approach as the latter would require the use of numerous proxy servers, which increases centralisation. Additionally, the use of blockchain replaces the need for a centrally operated public bulletin board.

\subsection{Identity Generation}

The proposed election system combines a blockchain-based online voting system with traditional paper-ballot polling stations for redundancy. Through this hybrid approach, voters are permitted to cast their vote in person if the electronic system malfunctions or fails, or they wish to override their online vote. In both cases, voters must authenticate their identity using their e-ID card.

Typically, existing e-IDs store a public/private key pair that is linked to the identity of the individual for them to authenticate to online services or to sign documents using their identity. The government stores this link in a centralised database, which the public can query to verify signatures. The precise mechanism by which these e-IDs are generated and managed by the government is outside the scope of the present work. For the present proposal, an additional public/private keypair $(\alpha, \beta)$ is generated when the e-ID is issued. However, the public key $\alpha$ is not linked to the holder of the e-ID card. Instead, the public key is published onto the blockchain upon generation. The purpose of this keypair is to permit digital signatures to be accredited, but only to {\it in all other respects anonymous} citizens.\footnote{Inevitably, the creation of such keypairs requires the participation of trusted parties, since, at some point, both the new keypair and its owner's identity are in the same place at the same time.} The precise mechanism by which these additional public/private key pairs are generated and put on the blockchain is also outside the scope of the present work, since it will depend heavily on the e-ID management system and will undoubtedly have a lot of commonality with the manner in which other derivative IDs are generated from the government e-ID. We note that the only moment at which a voter's real identity and the anonymous keypair $(\alpha, \beta)$ coexist is at issuance; once $\alpha$ is published on the blockchain, no observer can associate it with its holder. Consequently, a compromise of the issuing infrastructure could weaken voter privacy, but vote secrecy would remain protected by the encryption of the ballots themselves.

\subsubsection{Election Creation}

An election is created as a smart contract deployed on the chosen blockchain (Ethereum for our prototype). For every election, parameters such as voting options and the ending date must be defined. Most importantly, a pair of public and private keys $(P,S)$ is generated using a homomorphic encryption scheme. The public key $P$ is attached to the contract, while the private key $S$ is split amongst multiple keyholders using a secret sharing scheme, such as that proposed by Shamir \cite{shamirSecret}, $S \rightarrow S_1 \ldots S_q$. The purpose of this key pair is, on the one hand, to permit the encryption of ballots, and on the other, to permit the later tallying of the votes homomorphically.

Measures must be undertaken to discourage collusion between the several keyholders of $S$, as it could lead to individual votes being decrypted illegitimately. Therefore, the number of keyholders should be as high as practically possible. Additionally, keyholders must have a vested interest in not colluding with each other to compromise the integrity of the election. Keyholders could thus include representatives from competing political parties, or members of a committee of international observers, an approach to trust distribution among mutually distrusting parties consistent with that taken in \cite{bayan2024privacy}.

Information regarding candidates or political parties standing in the election must also be stored securely. For instance, if photographs of candidates or party logos are included on the ballot, they should be stored on a decentralised system such as IPFS \cite{ipfs} to eliminate the risk of hacking or tampering.

\subsubsection{Registration Phase}

\begin{figure}
\centering
\includegraphics[width=0.85\textwidth,
                 clip=true,
                 keepaspectratio=true,
                 viewport=40 615 530 740]{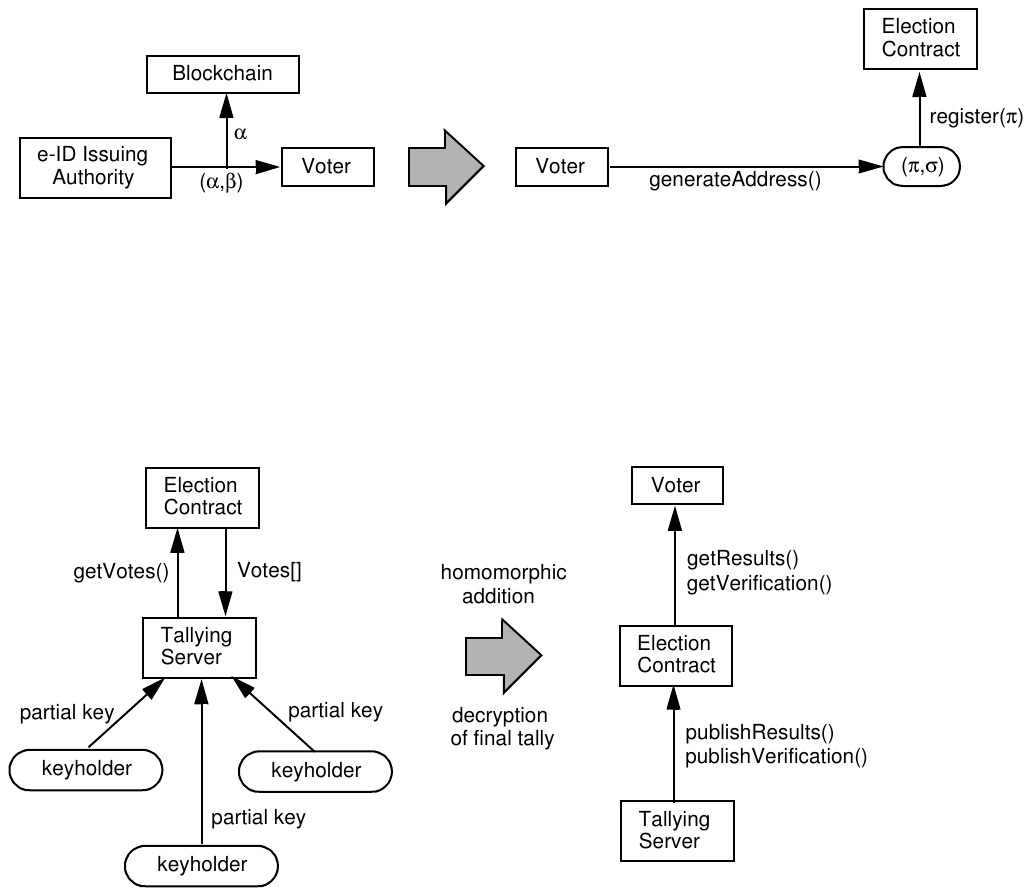}
\caption{e-ID Issuance and Registration Phase}
\label{fig-registration-phase}
\end{figure}

A list of anonymous public keys $\alpha_v$ held by eligible voters $v$ is publicly available, as they are generated and published whenever new e-ID cards are issued. A voter wishing to cast a vote electronically generates an address and public/private key pair $(\pi_v, \sigma_v)$ compatible with the election blockchain. Next, during the \textbf{registration phase}, $v$ registers for an election by signing, with the anonymous private key $\beta_v$, a message containing $v$'s voting address $\pi_v$. This message is then published to the election smart contract for registration, and adds the address $\pi_v$ to the list of eligible voters. The process is illustrated in Fig. \ref{fig-registration-phase}.

\subsubsection{Voting Phase}

During the \textbf{voting phase}, to prevent voter coercion, voters are permitted to cast multiple votes before the end of the election. Only the most recent vote will be counted. This phase consists of the following steps, using the voting keypair $(\pi_v, \sigma_v)$:

\begin{enumerate}

\item The voter’s client encrypts their ballot $b_v$ using the public key $P$ provided by the election contract, $\text{Enc}_P(b_v)$, and signs it using $\sigma_v$, yielding $\text{Sig}_{\sigma_v}(\text{Enc}_P(b_v))$.

\item The resulting ciphertext is then published to the election contract through a transaction.

\item The election contract checks (using $\pi_v$) that the election has not concluded and that $v$ is eligible to cast a ballot. If this is not the case, the transaction fails.

\item The election contract stores the encrypted ballot. If the transaction consists of a replacement vote, the contract disregards the voter’s previous ballot.

\end{enumerate}

\begin{figure}[!b]
\centering
\includegraphics[width=0.75\textwidth,
                 clip=true,
                 keepaspectratio=true,
                 viewport=35 280 455 515]{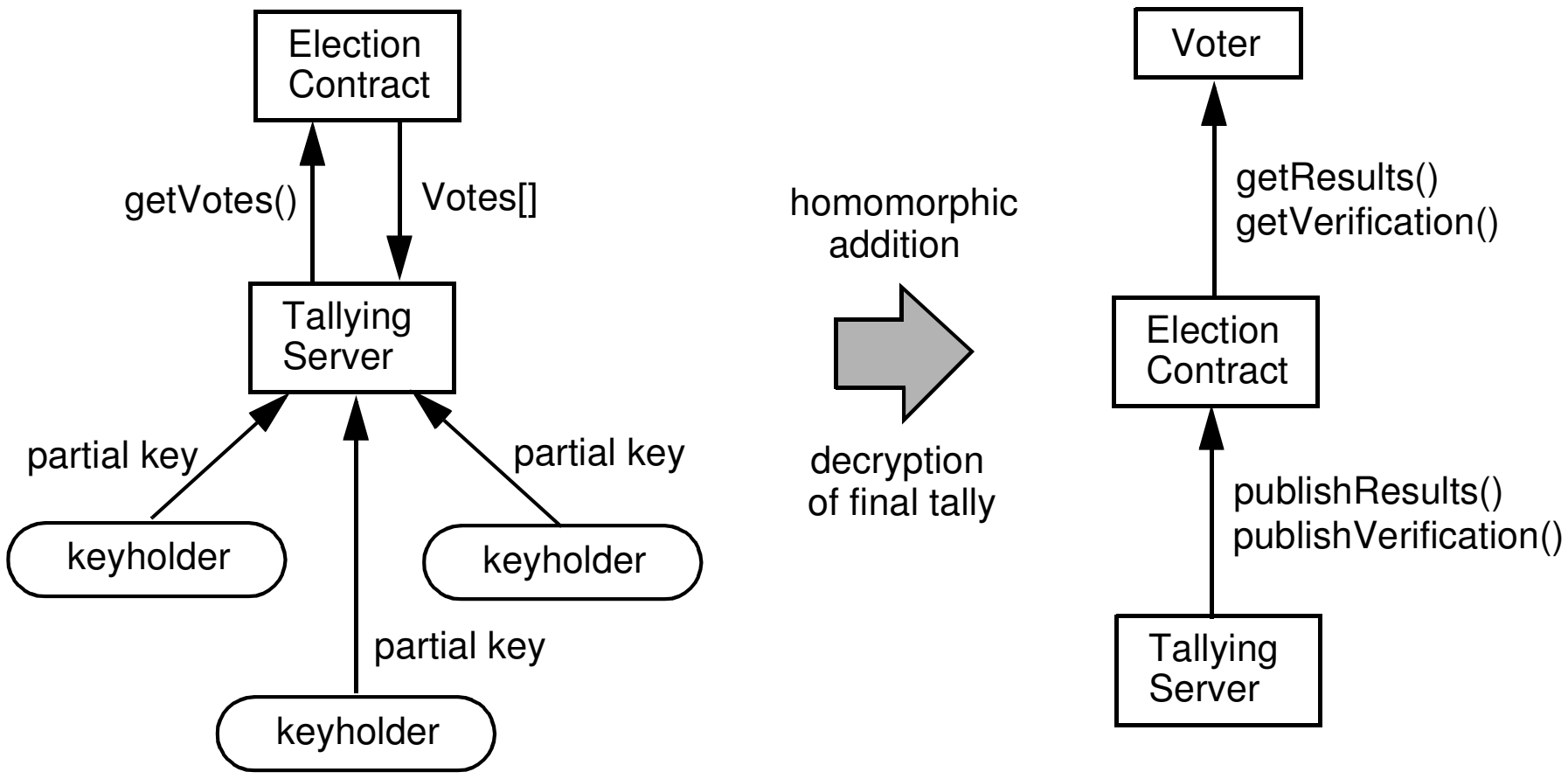}
\caption{Tallying Phase}
\label{fig:tallying-phase}
\end{figure}

\subsubsection{Tallying Phase}

Once the voting phase is over, the \textbf{tallying phase} begins. This phase consists of the following steps:

\begin{enumerate}

\item The tallying server requests the list of encrypted ballots from the election contract, unwraps the signatures using the published $\pi_v$ for each voter $v$, which yields a set of $\text{Enc}_P(b_v)$ items. Any encrypted ballots corresponding to legitimately cast paper ballots (which must include $\pi_v$ in a suitable form) are discarded at this point.

\item The encrypted items are added homomorphically to produce a ciphertext containing the final results of (the electronic part of) the election, $\text{Enc}_P(\sum_v\,b_v)$.

\item Election officials or keyholders recombine their private key parts, $S_1 \ldots S_q \rightarrow S$, and decrypt $\text{Enc}_P(\sum_v\,b_v)$ to obtain the results of the election $\sum_v\,b_v$.\footnote{We describe below how $\sum_v\,b_v$ encodes totals for individual candidates.}

\item Cryptographic evidence is generated to demonstrate the correctness of the tallying process; in our implementation this is the negligible-knowledge verification data described in Section \ref{sssec:nkp}, in keeping with the broader principle of using blockchain-anchored evidence to verify the integrity of a process without a trusted intermediary \cite{bayan2024blockchain}.

\item The electronic results and the verification proof are published to the election contract.

\item The electronic results are combined with any paper results and made public for the final result of the election.

\end{enumerate}

The tallying server does not have to be any specific centralised server. Rather, it can be any appropriately secure device that can perform the above calculations without revealing sensitive internal details. The process should take place formally at an event open to the public. This means that all the keyholders must convene at the tallying to publicly recombine their partial keys, to reinforce the perception that the election was carried out fairly and correctly, thus to maintain public trust in the election process. Once all the votes have been tallied homomorphically and the subsequent proofs have been published onto the blockchain, the keys $P,S,S_1 \ldots S_q$ must be destroyed to prevent reconstruction of individual ballots.

\subsubsection{Verification Phase}

One or more instances of the \textbf{verification phase} can take place any time after the election results and proofs are published. Any party, including voters and auditors, can examine the published results and verification proofs to ensure the election was carried out correctly. Thereby, any instances of fraud or manipulation during the tallying process can be detected easily. The verification process must not depend on any communication between the auditor and the tallying server, given that the latter is taken offline after the tallying phase. Details are given below.

\section{Implementation}
\label{sec-impl}

A working prototype of the system proposed was developed. This section describes the design in further detail. The source code of the implementation is publicly available on GitHub.\footnote{\url{https://github.com/tbayan/eVoting_paper_code}}

\subsection{Tools and Technologies}

TypeScript \cite{typescript} was chosen to develop the user interface because it supports strong static typing, which helps prevent unexpected runtime exceptions during voting. React \cite{react} and Material UI \cite{mui} were used to design frontend components due to the first author’s familiarity with both libraries. Additionally, ethers.js \cite{ethers.js} provided the ability to interact with the Ethereum blockchain; it was chosen over web3.js \cite{web3.js} owing to its thorough documentation, small size, and robust support for TypeScript and testing. The Ethereum blockchain is most appropriate as it is currently the most decentralised smart contract platform \cite{mostDecentralised}, with Solidity being the language of choice due to its wide usage and strong community support. Moreover, contracts written in Solidity are supported by any EVM-based network, meaning that the election system could easily be deployed on other blockchains as necessary.

Hardhat \cite{hardhat} was used for smart contract development. This choice was primarily due to the powerful debugging capabilities of Hardhat over alternatives such as Truffle \cite{truffle}. Automated unit tests were written using the Hardhat toolbox and run using Mocha \cite{mocha}. Smart contracts were not deployed on the Ethereum Mainnet as the cost of gas was exorbitantly high. Instead, they were published on a local Ethereum blockchain integrated within Hardhat for initial testing before being deployed on the Sepolia testnet for further experimentation, following the deprecation of older testnets such as Ropsten in late 2022.

\subsection{Techniques and Methodology}

A self-contained Paillier module was implemented for this work, since standard libraries do not expose the random factor used during encryption. Encryption keys are generated with a size of 2048 bits to prevent brute-forcing and to ensure security. This is necessary because, given an encryption $\text{Enc}_{(N, g)}(M,r)$, the decryption algorithm $\text{Dec}_\lambda(C)$ does not directly reveal the random factor $r$; the enhanced decryption described in \cite{paillier} is needed for that, and it is what the negligible-knowledge verification below relies on.

\subsubsection{Ballot Encoding}

\begin{table}
\caption{Example of an election with each voting option \\ being assigned 2 digits in the encoded ballot.}
\begin{center}
\begin{tabular}{|c|c|c|c|c|}
\specialrule{2pt}{0pt}{0pt}
\textbf{Voter} & \textbf{Party A} & \textbf{Party B} & \textbf{Party C} & \textbf{Encoded Ballot} \\ \specialrule{1.2pt}{0pt}{0pt}
1 & x & & & 01 00 00 \\ \hline
2 & & x & & 00 01 00 \\ \hline
3 & & & x & 00 00 01 \\ \hline
4 & x & & & 01 00 00 \\ \hline
5 & x & & & 01 00 00 \\ \hline
6 & & & x & 00 00 01 \\ \hline
7 & x & & & 01 00 00 \\ \hline
8 & & x & & 00 01 00 \\ \hline
9 & & & x & 00 00 01 \\ \hline
10 & x & & & 01 00 00 \\
\specialrule{1.2pt}{0pt}{0pt}
\textbf{Total}\rule{0pt}{2.5ex} & 5 & 2 & 3 & 05 02 03 \\
\specialrule{2pt}{0pt}{0pt}

\end{tabular}
\label{table-encode-example}
\end{center}
\end{table}

The sheer scale of national elections means that the size of payloads published to the blockchain is a significant concern. As a result, creating a ciphertext for every voting option is impractical as the amount of data and the number of steps required to compute the final result would be too large. Therefore, the entire ballot is encoded into one single plaintext, with each candidate/political party being allocated a disjoint contiguous range of digits in the plaintext, each large enough that when all the plaintexts are added together, the entire electorate could all vote for the same candidate, without causing overflow between ranges.

Table \ref{table-encode-example} shows an example of an election with three voting options and 10 eligible voters. For this example, the maximum number of votes for any party is 10. Therefore, two digits are allocated to each candidate, with this system supporting a maximum number of 99 votes for each voting option. Each encoded ballot can then be encrypted homomorphically and published to the blockchain. The resulting ciphertexts can be added together and decrypted to get the encoded total tally of the election. Larger-scale elections can easily be scaled by changing the number of digits designated for each candidate/party. For the current prototype, 9 digits were assigned to allow for a maximum of 999,999,999 votes for each voting option.

\subsubsection{Negligible-Knowledge Verification}
\label{sssec:nkp}

Proving the correctness of the election would be trivial if the private key used throughout were published at the end of the election. However, this would mean that individual votes could be decrypted and potentially traced back to the voter, which is unacceptable. Nevertheless, the use of the Paillier Cryptosystem means that
verification of the tally without revealing individual votes can be provided.

We observe that a simple method exists for {\bf P} to convince {\bf V}
that tallying has been done correctly. It again uses the properties of
the Paillier system. Thus suppose that the tally has produced encrypted
result $C = \text{Enc}_P(\sum_v\,b_v,w=\prod_v\,r_v)$, where $b_v$ is
$v$'s ballot and $r_v$ is the random factor used to encrypt $v$'s ballot
under key $P$. {\bf P} decrypts $C$ to obtain $M = \sum_v\,b_v$ and $w$,
and publishes both $M$ and $w$. This allows {\bf V} to verify that $C$
is indeed obtained by encrypting $M$ using public key $P$ and random
factor $w$.

Although $w$ is revealed, it does not reveal any individual $b_v$,
since each $b_v$ is encrypted using its own $r_v$ and any adequate
implementation of the Paillier system chooses each $r_v$ uniformly
randomly from $\mathbb{Z}_N^*$. So $w$ is the modular product of all
the $r_v$'s and only reveals anything if all but the last $r_v$ have
already been guessed (in which case the last $r_v$ is given by modular
division). But if all but the last $r_v$ (and thus all but the last $b_v$)
are available, then the last $b_v$ is trivially derivable from $M$ and so,
deducing the last $r_v$ gives nothing new. Of course, this is not
zero-knowledge (since $w$ has indeed been revealed), but it is legitimate
to call such an approach a negligible-knowledge proof of correctness of
tallying. Of course, how secure such a negligible-knowledge technique is,
can depend heavily on the size of the electorate and the number of
ballots cast. If there are many ballots and $\mathbb{Z}_N^*$ is large,
the technique is a lot more secure than if these properties do not hold.
A more quantitative discussion is given in Section \ref{sec-sec-anal}.

\subsection{The Prototype}

The prototype described in this paper implements the proposed election system from the election creation phase up until the end of the tallying phase. The voter authentication and registration phases were not implemented as they require integration with existing national e-ID systems, which was out of scope for this work.

\subsubsection{Election Creation}

An \texttt{Election} is defined by an instance of the smart contract \texttt{Election.sol}. Upon creation, the creator must specify the voting options, the election end date, and the homomorphic public key used for vote encryption. The immutability of this data helps guarantee the integrity of the election as all of it is publicly available and verifiable. Once deployed, the smart contract stores voting options in structures named \texttt{VoteOption}, which contain a party’s name, acronym, and link to their logo. Votes are stored in a public array and linked to addresses using a \texttt{mapping} to enable replacement ballot functionality.

To save on gas costs, the factory design pattern is adopted to facilitate the creation of multiple elections. \texttt{Deployer.sol} is the factory contract which only contains the function \texttt{deployElection()}. As its name describes, this function can be called to deploy new instances of \texttt{Election.sol}. The function will emit a \texttt{ElectionCreated} event containing the Ethereum address to the newly deployed election and inform the user.

Any user can create an election in this implementation by using the \texttt{Create Election} page. However, once the contract is deployed, only the creator’s address can be used to publish the results of the election and the corresponding cryptographic proofs.

Voters can access an election by inputting the Ethereum address of the election contract they wish to vote in. This can be done via the \texttt{Change Election} page. Once an election is selected, information such as the election title and the public key is retrieved from the blockchain.

Voting can be carried out on the \texttt{Voting} page, which displays a list of parties alongside their logo, similar to a physical ballot. A user can then cast a vote by selecting their desired option. The encoded representation of the vote is encrypted locally, and the user is prompted to create a transaction in order to publish their vote onto the blockchain using the \texttt{recordVote()} method. Once this is complete, the smart contract will emit a \texttt{VoteCast} event, and the user will be shown a confirmation of their vote. As the vote option is encrypted, this is the only instance where the voter will be shown the vote option they have chosen; dismissing the notification will erase the value stored locally. If the transaction fails, the voter will be informed of the reason (e.g., the election has finished).

Tallying and generating the verification data are both done using the \texttt{Upload Results} page. By inputting the components of the private key, an election official can retrieve the final list of cast votes, homomorphically add them to obtain the ciphertext total $C$, and decrypt the final result by using the \texttt{Process Votes} button. The \texttt{Generate Proofs} button then produces the negligible-knowledge verification data of Section~\ref{sssec:nkp}: the encoded total $M$, and the combined random factor $w$ recovered during decryption, such that $C = \text{Enc}_P(M,w)$. The election results and the verification data are then published to the Ethereum blockchain. This is done via two separate transactions --- the election results must be uploaded \textbf{before} the verification data to prevent any tampering. For the prototype application, no secret sharing algorithm was implemented. Instead, the private key is re-created directly from its parameters $\lambda$ and $\mu$ (equivalently, from the primes $p$ and $q$).

\subsubsection{Verification Phase}

Upon publication of the results and relevant proofs, the election is complete. From this point, all the data regarding the election is immutable and is permanently stored on the Ethereum blockchain. Any party can then use the \texttt{Verification} page to confirm that the election was conducted successfully and the results published on the \texttt{Election Results} page are valid. The \texttt{Verification} page performs a series of calculations to determine this:

\textbf{Tallying Correctness:} The client retrieves the list of published votes and homomorphically computes the final ciphertext. This calculated ciphertext is then compared to the one published onto the smart contract to determine if the tallying process was carried out correctly.

\textbf{Decryption Correctness:} The client re-encrypts the published encoded total $M$ under the election public key $P$ using the published random factor $w$, and checks that $\text{Enc}_P(M,w)$ equals the published ciphertext total $C$, following Section~\ref{sssec:nkp}. This confirms that the published result is the true decryption of the tally, without the private key ever being revealed.

\textbf{Decoding Correctness:} The client decodes the published total $M$ into per-option counts and compares these with the results published on the smart contract.

\section{Fulfilment of Requirements}
\label{sec-req-ful}

To evaluate the success of this project, the initial criteria outlined in Section \ref{sec-req} are used.

\begin{itemize}

\item \textbf{Voter Authentication:} As the eligibility of voters is verified in the authentication phase, with only registered addresses being allowed to vote, this requirement is satisfied.

\item \textbf{Voter Privacy:} Votes are recorded as being cast by addresses, with no link between the voter and their voting address. Hence, this condition is fulfilled.

\item \textbf{Vote Secrecy:} Votes are encrypted client-side, and only the corresponding ciphertext is published to the blockchain. Only the result from homomorphically adding all votes is decrypted, ensuring the secrecy of each vote, after which the decryption keys are destroyed.

\item \textbf{Individual Verifiability:} Voters are presented with a notification indicating the vote they have cast. Additionally, the voting transaction is publicly visible on the blockchain, so they can confirm that their vote was cast as intended and will be counted during the tallying phase.

\item \textbf{Universal Verifiability:} The negligible-knowledge verification technique of Section~\ref{sssec:nkp} provides universal verifiability of the election results without revealing the private key used in the election.

\item \textbf{Trustlessness:} The proposed system does not rely on any centralised components other than the tallying server, which is only used for tallying computation.

\end{itemize}

Moreover, the prototype was also assessed against the Council of Europe’s e-voting standards. A vast majority of these were fully satisfied, with two notable exceptions:

First, the user interface of the prototype was not designed with accessibility in mind due to time constraints. However, this is not an issue with the voting system itself and can be quickly resolved if a more robust user interface were to be developed.

The second requirement relates to individual verifiability. This condition is not fully satisfied as the voter cannot decrypt the ciphertext of their vote to confirm that their intention was recorded accurately, as this would enable voter coercion. Instead, their intended choice is displayed when the voting transaction is successful, along with the encrypted vote, which they can view on the blockchain.

\section{System Evaluation}
\label{sec-eval}

\subsection{Performance}

\subsubsection{Computation Performance}

Performance testing was carried out using the updated implementation on a system running an AMD Ryzen 9 7950X3D processor with 124 GB of RAM. Vote encryption and homomorphic addition were measured as an average of 5 iterations; homomorphic addition was measured directly up to $10^6$ votes, and the entries for $10^7$ and $10^8$ votes are linear extrapolations from the $10^6$ measurement, since the cost of a single homomorphic addition does not depend on the number of votes already summed.

\begin{table}
\caption{Performance benchmarks of various operations \\ using the proposed implementation}
\begin{center}
\begin{tabular}{|r|rrr|}
\specialrule{2pt}{0pt}{0pt}
\multicolumn{1}{|c|}{\textbf{Number of Votes}} & \multicolumn{3}{c|}{\textbf{Time Taken (s)}}                                                                                                                                                                                                                                        \\
\specialrule{1.2pt}{0pt}{0pt}
\multicolumn{1}{|l|}{}                         & \multicolumn{1}{c|}{\textbf{\begin{tabular}[c]{@{}c@{}}Vote \\ Encryption\end{tabular}}} & \multicolumn{1}{c|}{\textbf{\begin{tabular}[c]{@{}c@{}}Homomorphic \\ Addition\end{tabular}}} & \multicolumn{1}{c|}{\textbf{\begin{tabular}[c]{@{}c@{}}NKP Verification\\ Data Generation\end{tabular}}} \\
\specialrule{1.2pt}{0pt}{0pt}
1                                              & \multicolumn{1}{r|}{0.0352}                                                              & \multicolumn{1}{r|}{0.00}                                                                     & 0.044                                                                                    \\ \hline
10                                             & \multicolumn{1}{r|}{0.0352}                                                              & \multicolumn{1}{r|}{0.00}                                                                     & 0.043                                                                                    \\ \hline
100                                            & \multicolumn{1}{r|}{0.0352}                                                              & \multicolumn{1}{r|}{0.00}                                                                     & 0.043                                                                                    \\ \hline
1000                                           & \multicolumn{1}{r|}{0.0352}                                                              & \multicolumn{1}{r|}{0.01}                                                                     & 0.042                                                                                    \\ \hline
10000                                          & \multicolumn{1}{r|}{0.0352}                                                              & \multicolumn{1}{r|}{0.09}                                                                     & 0.044                                                                                    \\ \hline
100000                                         & \multicolumn{1}{r|}{0.0352}                                                              & \multicolumn{1}{r|}{0.96}                                                                     & \multicolumn{1}{c|}{---}                                                                  \\ \hline
1000000                                        & \multicolumn{1}{r|}{0.0352}                                                              & \multicolumn{1}{r|}{9.53}                                                                     & \multicolumn{1}{c|}{---}                                                                  \\ \hline
10000000                                       & \multicolumn{1}{r|}{0.0352}                                                              & \multicolumn{1}{r|}{95.34\textsuperscript{*}}                                                 & \multicolumn{1}{c|}{---}                                                                  \\ \hline
100000000                                      & \multicolumn{1}{r|}{0.0352}                                                              & \multicolumn{1}{r|}{953.44\textsuperscript{*}}                                                & \multicolumn{1}{c|}{---}                                                                  \\
\specialrule{2pt}{0pt}{0pt}
\end{tabular}
\\ \footnotesize{\textsuperscript{*}linear extrapolation from the $10^6$-vote measurement, not directly measured.}
\label{table:addition-statistics}
\end{center}
\end{table}

Verifying the negligible-knowledge data, which involves a single re-encryption and comparison, takes 0.032 s regardless of the number of votes.

Under the proposed system, voting is the most common operation. On average, encrypting a vote takes 35 milliseconds, which is very efficient for individual voters. On the other hand, the tallying process is significantly slower as homomorphic addition is extremely computationally intensive; tallying speed is directly proportional to the number of votes recorded, as shown in Table~\ref{table:addition-statistics}. Although the time taken to tally 100 million votes is considerable, the extrapolated figure of some 16 minutes is still substantially lower than traditional manual tallying. A more powerful device or computer would reduce this even further. Aside from this, the time taken to produce the verification data is not a concern, as it does not vary with the number of votes. Generating the verification data amounts to a single decryption together with the recovery of the random factor $w$, and completes in well under one second, while verifying it requires only a single re-encryption. Therefore, computation-wise, the system is efficient enough to be used in large-scale, real-world elections.

\subsubsection{Blockchain Performance}

For this implementation, efforts were made to reduce the storage and computation used by smart contract calls as much as possible. This includes designing the smart contract with resource allocation in mind and avoiding any unnecessary memory allocation while utilising the optimiser built into Solidity to reduce code size and execution cost.

Measured with genuine 2048-bit Paillier ciphertexts (each ballot being a decimal string of some 1,230 digits), a first-time voting transaction costs approximately 975,000 gas, and a replacement vote approximately 267,000 gas, the bulk of which is the storage of the ciphertext itself. (Storing ballots in binary rather than decimal form would reduce this by roughly a factor of 2.4, without changing the conclusions that follow.) Ethereum blocks are currently generated approximately every 12 seconds, with the block gas limit set by validator vote and subject to change over time (30 million at the time of the original prototype in 2022, raised to 36 million by mid-2025 \cite{ethGasLimit}). Taking 36 million as representative, and assuming no other transactions, the network would support roughly 37 first-time votes per block, which translates to some 11,000 votes per hour, insufficient to support any meaningful election. This issue is further discussed in Section \ref{ssec-limitations} below.

\subsection{Unit Testing}

\begin{figure}
\centering
\includegraphics[width=0.7\textwidth]{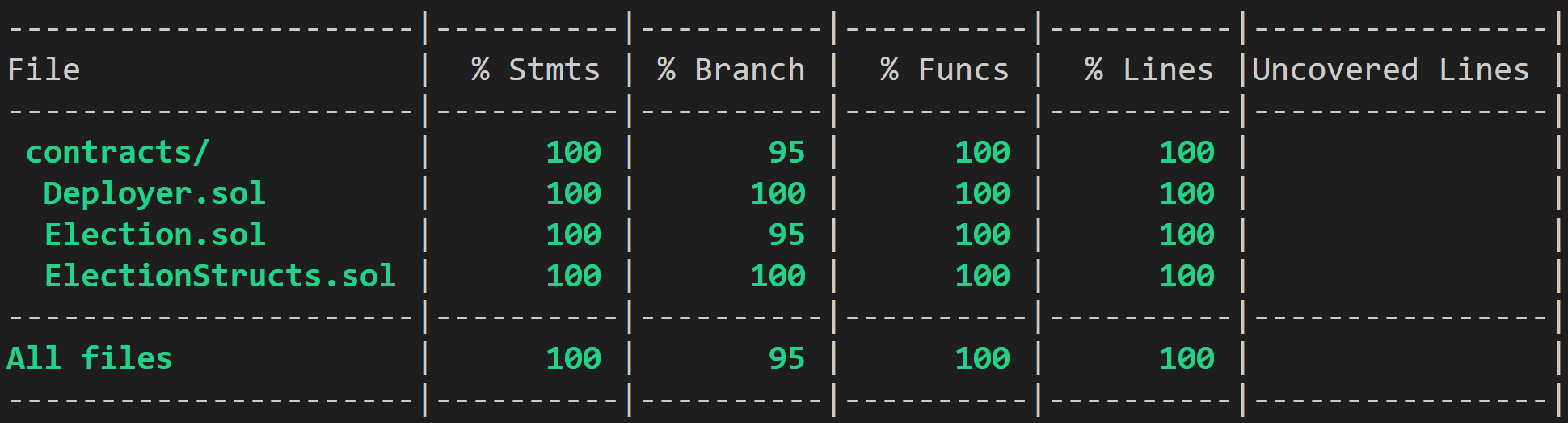}
\caption{Test coverage statistics for smart contract code}
\label{fig:addition-statistics}
\end{figure}

A series of unit tests was written to evaluate the system's usability, including an end-to-end test that exercises a complete election: encrypted voting, vote replacement, homomorphic tallying, publication of results and verification data, and independent verification of the outcome using public data alone. Test coverage statistics in Fig. \ref{fig:addition-statistics} show that 100\% of the smart contract code was covered. Thus, the voting system functions as intended.

\subsection{Limitations}
\label{ssec-limitations}

Although the proposed voting system satisfies the requirements of this project, it remains subject to a number of constraints. These issues are outlined below:

\textbf{Scalability:} The scalability of this voting system is dependent on the blockchain on which it is deployed. In terms of Ethereum, this is an issue as a huge number of transactions from a large national election will easily congest the network. Gas fees would rise to unacceptable levels, meaning that votes may not be published on the blockchain before the end of the election. Consequently, the final results would be invalid as a considerable number of votes would be discarded.

One potential solution is the use of a blockchain with a higher transaction throughput --- however, these networks are often considerably more centralised. Using a private blockchain would solve this issue. However, the system would grant centralised nodes the ability to censor votes or require each voter to run a node, which is impractical.

\begin{figure}
\centering
\includegraphics[width=0.7\textwidth]{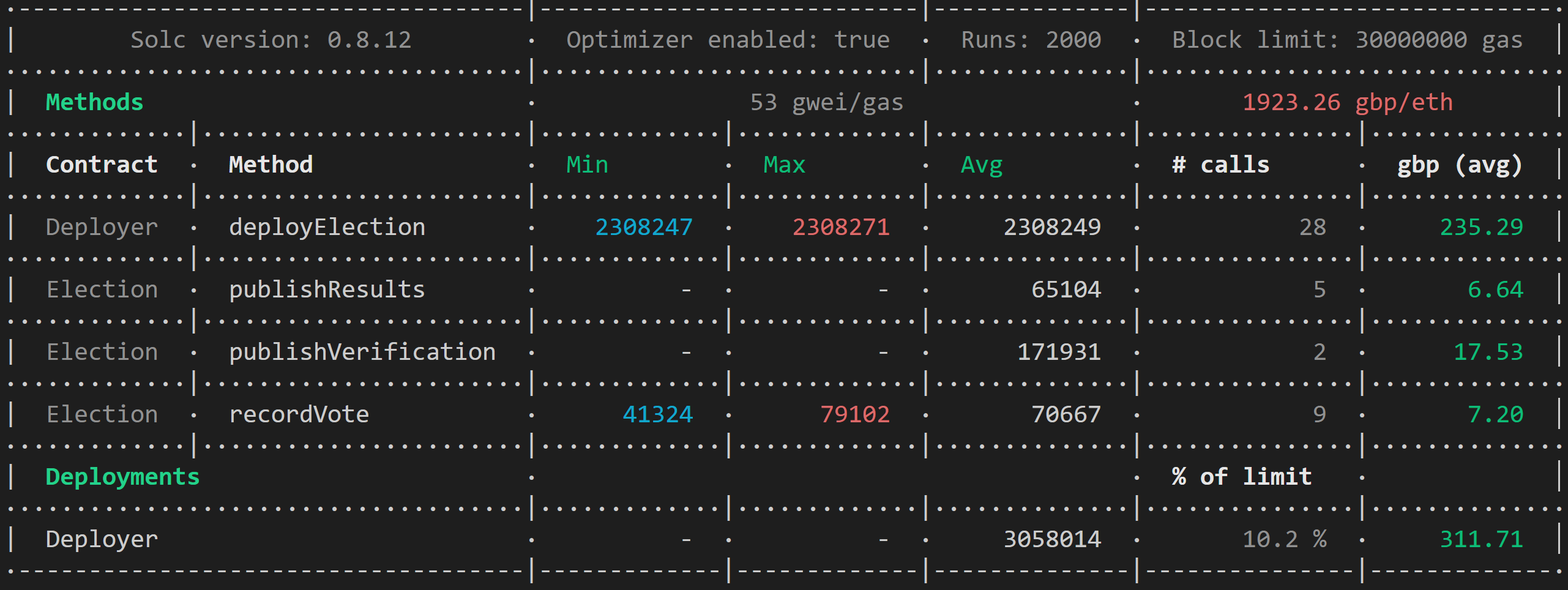}
\caption{Gas usage and cost per function}
\label{fig:gas-costs}
\end{figure}

\textbf{Cost:} The cost of utilising public blockchains as a means of storage is high by design to discourage unnecessary transactions and prevent malicious attacks on the network. In order to cast a vote, users must have sufficient Ethereum to pay gas fees for their transactions. As a result, voting may become less accessible since it is no longer free. Fig. \ref{fig:gas-costs} shows the gas usage and cost per function. With a first-time vote measured at some 975,000 gas, the fee for casting a ballot depends strongly on prevailing network conditions and on the ether price: at the low, uncongested gas prices seen on Ethereum mainnet in mid-2026 (under 0.1 gwei, with ether trading at around 1,900 USD), a first-time vote costs a small fraction of a US dollar; however, gas prices on Ethereum have historically spiked to tens of gwei during periods of high demand, at which point the same vote would cost tens of dollars --- prohibitively expensive for most voters. National elections, run over a fixed voting period, would be particularly exposed to this kind of demand spike as turnout builds toward the deadline. To remedy this, the election contract could be modified to refund gas costs to voters. However, this would simply transfer the cost to the election authority and indirectly to taxpayers. An alternative would be to use a private blockchain without any gas fees, but this would lead to some of the problems described above. A further alternative, not evaluated in this work, is to deploy the contracts on an Ethereum layer-2 rollup, where transaction fees are typically one to two orders of magnitude lower than on mainnet \cite{bayan2026dataset,bayan2026new} at the cost of an additional trust assumption in the rollup's operator or sequencer. 

\textbf{Device Security:} Voters are permitted to cast votes from their own personal devices, which increases the risk of electronic voting, given that research indicates that a large portion of mobile devices worldwide are infected with malware \cite{kasperskyMobile}. Compromised devices could easily have their vote manipulated without the voter being aware. This type of attack would scale massively and would be extremely difficult to detect. A potential solution is to use this voting system without remote capabilities. Instead, voters could use electronic voting machines in person that are compatible with the proposed system. Alternatively, strong anti-malware detection capabilities could be built into the system to prevent voters from voting if their devices are compromised. However, this is unlikely to be completely effective.

\textbf{Malformed Ballots:} The smart contract does not verify that a submitted ballot is a well-formed Paillier ciphertext under the election's public key before storing it. A single malformed ballot, whether from a malicious voter or a faulty client, corrupts the homomorphic product used for tallying and would need to be identified and excluded before the tallying phase, most straightforwardly by having the tallying party attempt the homomorphic addition incrementally and flag the offending entry. A zero-knowledge proof of ciphertext well-formedness attached to each vote would close this gap on-chain, at the cost of additional computation and gas per vote; we leave this as future work.

\section{Security Analysis}
\label{sec-sec-anal}

In this section we examine the security properties of the proposed scheme
a little more formally. Since certain aspects of our proposal are treated
as black boxes, such as the national e-ID scheme, the mechanism it uses to
create verified but anonymous voting keys, the blockchain itself, and
the secret sharing scheme used for maintaining the secret key used for tallying,
these will be assumed to be sufficiently secure that they do not undermine
any security properties we consider in more detail.

Mostly, the security properties we consider depend on the well-known
properties of the Paillier cryptosystem \cite{paillier}, by now a textbook
topic \cite{KatzLin:21,Smart:16,DelKneb:15}; a nice summary can be found
in \cite{Wiki:Paillier}. The key fact needed is that if
$p$ and $q$ are two large primes of comparable size, and $p q = N$, there
is an isomorphism between the groups $\mathbb{Z}_N \times \mathbb{Z}_N^*$
and $\mathbb{Z}_{N^2}^*$, given by:
\begin{align*}
& f : \mathbb{Z}_N \times \mathbb{Z}_N^* \rightarrow \mathbb{Z}_{N^2}^* \\
& f(a,b) = [ (1+N)^a \cdot b^N \mod N^2 ]
\end{align*}
Additionally, while the given function $f$ is efficiently computable,
its inverse is not, and is a problem believed to be of difficulty
comparable to that of factoring. A consequence of the isomorphism
and the hardness of the inversion problem is that a uniform element
$y \in \mathbb{Z}_{N^2}^*$ corresponds to a uniform element
$(a,b) \in \mathbb{Z}_N \times \mathbb{Z}_N^*$, with independently
uniform $a \in \mathbb{Z}_N$ and uniform $b \in \mathbb{Z}_N^*$.

Since our scheme uses the Paillier cryptosystem `out of the box',
the standard security properties of Paillier apply. Most notably,
by reduction to the Decisional Composite Degree Residuosity Problem,
a problem believed to be intractable, Paillier encryption is
{\sf IND-CPA}\footnote{{\sf IND}istinguishability (between two
encryptions) under {\sf C}hosen {\sf P}laintext {\sf A}ttack.}
secure.

One fact that the textbook {\sf IND-CPA} property does not take into
account is that the number of possible plaintexts in a voting application
will be `small'. Thus, if the security parameter $\zeta$ is taken as
$\min(\log p,\log q)$, then the number of possible plaintexts
(i.e.~unencrypted ballots) will be $\mathrm{poly}(\zeta)$ bounded.
It is therefore vital that the random factors used in encrypting
individual ballots are never disclosed. Otherwise a PPT$(\zeta)$-bounded
adversary could simply brute-force any encypted ballot within permitted
resource constraints.

{\sf IND-CPA} security for Paillier does not extend to chosen cyphertext
attack, {\sf IND-CCA}. While any randomised encryption scheme produces
a randomised cyphertext, its decryption must be deterministic (otherwise
it is useless). For Paillier, its homomorphic property is its Achilles
heel for {\sf CCA}. Thus, if an adversary has some voter's encrypted ballot
$\text{Enc}_P(b_v)$, and has the means to obtain decryptions of its choice
(other than of $\text{Enc}_P(b_v)$ itself), he may obtain the encryption
of $1$, i.e.~$\text{Enc}_P(1)$, and then ask for the decryption of
$[ \text{Enc}_P(b_v) \times \text{Enc}_P(1) \mod N^2 ]$, from which $b_v$
is readily obtained. The same approach may be used in the standard
{\sf IND-CCA} challenge protocol, in which the adversary chooses the
plaintexts whose decryptions he is asked to distinguish --- this being
easy if he can ask for decryptions of simple modifications of his
plaintexts, as indicated. In general, the CCA defect of the Paillier
system can be addressed, see e.g.~\cite{BellDeEtAl:98,DolDwNa:00,Fisch:05},
but any suitable modification would ruin the tallying process.

For verification of the tallying process, our scheme offers a simple
negligible-knowledge technique. This relies on the self-blinding abilities
of multiple factors drawn from a suitable random distribution when combined
using the operations of a suitable group. Thus, if $\mathit{Dist}$ is a
probability distribution over a group $G$, given $\rho \in G$, and that
$(\forall g \in G \bullet \mathit{Dist}(g) = \mathit{Dist}(\rho \cdot g))$
holds, then $\mathit{Dist}$ and $\mathit{Dist} \circ \rho$ are
probabilistically indistinguishable. Applying this to tally verification,
we know that the tally cyphertext $C$ is publicly derived, and its
corresponding plaintext $M$ is made public. The negligible-knowledge
scheme proposes simply publishing the random factor $w$ that helps encrypt
$M$ to get $C$, derivable during decryption using the secret key $S$. The
only issue is whether revealing $w$ risks disclosing any individual ballot
$b_v$. But $[ w = \prod_v\,r_v \mod \mathbb{Z}_{N}^* ]$, and all the $r_v$
themselves are drawn uniformly randomly from $\mathbb{Z}_{N}^*$.
So the distribution of $w$ over $\mathbb{Z}_{N}^*$ will be uniform
provided at least one $r_v$ is uniformly distributed over
$\mathbb{Z}_{N}^*$, since a uniform distribution over a group is invariant
under displacement by any group element. But all the contributing
$r_v$ are uniformly distributed over $\mathbb{Z}_{N}^*$, so knowledge
of $w$ reveals nothing about any $r_v$, and therefore, nothing about
its corresponding $b_v$ is disclosed. The scheme is not zero-knowledge
since something concerning the ballots is indeed revealed. But what is
revealed is a random function of any ballot, thus acceptable from a
security perspective.

\section{Conclusion}
\label{sec-conc}

The proposed system demonstrates that a secure and practical electronic voting system can be built while leveraging blockchain technology effectively. In contrast to many proposals found in existing literature, this model utilises blockchain technology to address the intricacies of large-scale voting by eliminating centralisation during both the voting process and the tallying of results. Most importantly, the negligible-knowledge verification technique ensures the integrity of elections held through this system without the need for trusted auditors.

The work reported raised several issues deserving further investigation. Among these, we can point to the question of performance at the scale of a system as described, as well as the cost implications of using a public versus non-public blockchain. Another is the generic question of {\it certified anonymity}, i.e. of ensuring that a participant in some cryptographically protected activity remains anonymous, but possesses some particular attributes not available to all (see e.g.
\cite{Banach:21} for a similar situation). In our case, the attributes involved citizenship and eligibility to vote. Thus, it is hoped that further developments along the lines described here can lead to systems that are more realistic as regards deployment in elections that genuinely count.

\section*{Code Availability}

The full implementation described in this paper (the smart contracts, the Paillier cryptographic library supporting negligible-knowledge verification, the automated test suite, and the benchmark scripts) is openly available at \url{https://github.com/tbayan/eVoting_paper_code}.

\bibliographystyle{model1b-num-names}
\bibliography{zzzz-evoting}

\end{document}